\documentclass[12pt,a4paper]{article}
\usepackage[T1]{fontenc}
\usepackage[utf8]{inputenc}
\usepackage{lmodern,microtype}
\usepackage[margin=25mm]{geometry}
\usepackage{amsmath,amssymb,amsthm,mathtools,bm}
\usepackage{graphicx,booktabs,array}
\usepackage[shortlabels]{enumitem}
\usepackage{xcolor}
\usepackage[colorlinks=true,linkcolor=blue!45!black,citecolor=blue!45!black,urlcolor=blue!45!black]{hyperref}
\hypersetup{pdftitle={Least-squeezing reference vacua},pdfauthor={Alejandro Corichi and Jer\'onimo Cortez}}
\numberwithin{equation}{section}
\theoremstyle{plain}
\newtheorem{theorem}{Theorem}[section]
\newtheorem{proposition}[theorem]{Proposition}
\newtheorem{lemma}[theorem]{Lemma}
\newtheorem{corollary}[theorem]{Corollary}
\theoremstyle{definition}
\newtheorem{definition}[theorem]{Definition}
\theoremstyle{remark}
\newtheorem{remark}[theorem]{Remark}
\newcommand{\Om}{\Omega}
\newcommand{\Tr}{\operatorname{Tr}}
\newcommand{\Sp}{\operatorname{Sp}}
\newcommand{\spl}{\mathfrak{sp}}
\newcommand{\diag}{\operatorname{diag}}
\newcommand{\spec}{\operatorname{spec}}
\newcommand{\dd}{\mathrm{d}}
\newcommand{\R}{\mathbb{R}}
\newcommand{\C}{\mathbb{C}}
\newcommand{\sq}{{\rm sq}}
\newcommand{\rot}{{\rm rot}}
\newcommand{\Min}{\operatorname{Min}}
\newcommand{\Hc}{\mathcal H}
\newcommand{\Sn}{\mathcal S_n}
\allowdisplaybreaks[1]

\title{\textbf{Least-squeezing reference vacua}\\[5pt]\large Instability, canonical charts and cosmological perturbations}
\author{Alejandro Corichi$^{1}$ and Jer\'onimo Cortez$^{2}$\\[6pt]
\small $^{1}$Centro de Ciencias Matem\'aticas, Universidad Nacional Aut\'onoma de M\'exico,\\ \small UNAM-Campus Morelia, A. Postal 61-3, Morelia, Michoac\'an 58190, Mexico \\ \small{\tt{corichi@matmor.unam.mx}}\\[2pt]
\small $^{2}$Departamento de F\'isica, Facultad de Ciencias,\\ \small Universidad Nacional Aut\'onoma de M\'exico, Ciudad de M\'exico 04510, Mexico \\ \small{\tt{jacq@ciencias.unam.mx}}}
\date{}
\begin{document}
\maketitle

\begin{abstract}
A squeezing parameter has meaning only relative to a reference vacuum. For a stable mode the instantaneous ground state is the natural reference; for an unstable or marginal mode, such as a cosmological perturbation outside the Hubble radius, there is none, and whether one exists depends on the canonical variables. We propose to use the vacua that the instantaneous dynamics squeezes least. The squeezing power of a quadratic Hamiltonian at a vacuum, the size of its pair-creating part, is the speed at which the dynamics moves that vacuum through the space of Gaussian states. It is bounded below by the sum of the squared Lyapunov exponents, and the bound is attained exactly when the generator is diagonalizable. The minimizers are the ground state of a positive Hamiltonian, a unique vacuum exactly when the dynamics is strongly stable in Krein's sense, a family generated by the flow when it is unstable, and none at a transition; mathematically, this is the Kempf--Ness problem for the symplectic group. A time-dependent change of canonical variables acts on these references only through its Maurer--Cartan form, so at each time they select a Fock representation that is insensitive to redefinitions of the momentum but not to rescalings of the field, as in the uniqueness results for Fock quantization in cosmology. In de Sitter space the squeezing of the Bunch--Davies state relative to them is given in closed form; outside the Hubble radius it grows at $3/2$, $1/2$ or $1$ per $e$-fold, depending on the chart and on the member of the family. For periodic systems the minimal squeezing per period is the Floquet exponent.
\end{abstract}

\section{Introduction}\label{sec:intro}

A pure Gaussian state of a linear system is the vacuum of a compatible complex structure on its phase space, equivalently of a compatible metric $g$~\cite{RV,BHY,HacklBianchi}. Squeezing is then a relation between two such vacua, a \emph{relative vacuum}: its invariants are the eigenvalues $e^{\pm2r_i}$ of $g_0^{-1}g$, which fix particle content, overlaps and extremal variance ratios~\cite{RV}. A squeezing parameter means nothing until the reference $g_0$ is specified, and whether inflation squeezes at all depends on that choice~\cite{ABRM}. Cosmology makes the point sharply. In de Sitter space the Bunch--Davies state has $\sinh r_k=1/(2|k\eta|)$ relative to the reference of the standard squeezing formalism~\cite{GS,AFJP} and $\sinh r_k=1/(2k^2\eta^2)$ relative to the vacuum that a radiation era beginning at $\eta$ would select~\cite{RV}. These two references belong to the two canonical charts compared by Grain and Vennin~\cite{GV}. In three spatial dimensions the first comparison is not unitarily implementable; the second is.

For a stable mode the natural reference is the instantaneous ground state, the vacuum of the instantaneous Hamiltonian. This prescription has well-known limitations. It depends on the canonical variables, since a time-dependent canonical transformation changes the Hamiltonian~\cite{Fulling,GV}. In field theory it can produce unphysical particle creation~\cite{Fulling,BirrellDavies}. Most importantly for us, it does not exist when the instantaneous Hamiltonian is not positive. A Mukhanov--Sasaki mode $\chi$ with Hamiltonian $\frac12[p_\chi^2+(k^2-a''/a)\chi^2]$ is a free particle at $k^2=a''/a$ and an inverted oscillator after it. The field itself, $\varphi=\chi/a$ with momentum $\pi=a^2\varphi'$, has instead the positive Hamiltonian $\frac12(\pi^2/a^2+a^2k^2\varphi^2)$ at all times. Whether an instantaneous ground state exists is therefore a property of the chart, and we shall see that the field chart pays for its ground state in the ultraviolet. In~\cite{RV} we concluded that, for such modes, ``a reference has to be supplied by other physical input.'' Several prescriptions supply it by other means. Some impose conditions on the renormalized energy at one instant~\cite{ANA,FP22,FP}. States of low energy minimize a smeared energy density~\cite{Olbermann}. Hamiltonian diagonalization adapts the canonical variables to the dynamics~\cite{ENMM}.

In this paper we take a different route, which uses only the geometry of the space of vacua. Relative to a reference $g$, the generator $F$ of a quadratic dynamics splits into a part that preserves $g$ and a part that squeezes it~\cite{RV}. Only the second changes relative squeezing, and its size is the speed with which the flow moves $g$. We call a reference \emph{least squeezing} if it minimizes this speed. For a stable mode the ground state is not moved at all, so least squeezing extends the ground-state prescription. The question is what it gives where the ground state does not exist.

A companion paper~\cite{PRD} takes the complementary view. It fixes the ground state of the field Hamiltonian as a benchmark and asks how far bounded changes of the initial state and of the reference can move the reported squeezing, and how far a reference must depart from the benchmark to remove the late-time growth. Here we ask which references the dynamics itself suggests. The benchmark of~\cite{PRD} is one of them, the least-squeezing reference of the field chart, and the least-squeezing references of the conformal charts are explicit examples of the departures quantified there (Section~\ref{sec:cosmo}).

Our results are the following.
\begin{enumerate}[(i)]
\item \emph{The variational problem} (Section~\ref{sec:variational}). The squared norm $\Phi$ of the squeezing part is bounded below by $\Lambda(F)$, the sum of the squared real parts of the eigenvalues of $F$, one per pair. Equality holds exactly when the rotating and squeezing parts of $F$ commute. The bound is attained if and only if $F$ is semisimple. $\Phi$ is convex on the space of vacua, and its minimizers form a totally geodesic orbit of the centralizer of $F$. This orbit is a single point exactly when the flow is strongly stable, that is, when every nearby quadratic Hamiltonian is also stable. Stable flows with a positive Hamiltonian thus have their ground states as least-squeezing references. Unstable flows have a family of them, squeezed at the rate of the classical Lyapunov exponents. Marginal flows have none.
\item \emph{Dynamics} (Section~\ref{sec:dynamics}). The distance from any state to the least-squeezing set is conserved by a fixed generator. For slowly varying generators it is an adiabatic invariant in the stable case but not in the unstable one; we give the exact one-mode identities behind both statements.
\item \emph{Canonical charts} (Section~\ref{sec:charts}). A change of chart $T(t)$ acts on the least-squeezing references only through its Maurer--Cartan form $T^{-1}\dot T$. A momentum redefinition $p\mapsto p-f\chi$ moves them by $|\dot f|/4k^2$, against $|f|/2k$ for fixed-frequency references, while a rescaling of the field moves them by $|\dot s/s|/2k$. On a three-torus this selects, at each time, a Fock representation insensitive to momentum redefinitions but not to rescalings. This is consistent with the uniqueness results for Fock quantization~\cite{CMV,CGCMV,CMV21}.
\item \emph{Cosmological perturbations} (Section~\ref{sec:cosmo}). In any FLRW background, adiabatic states lie at relative squeezing $|(a''/a)'|/8k^3$ and $|\Hc'|/4k^2$ from the least-squeezing references of the two conformal charts. In the chart of the field itself the least-squeezing reference is the ground state of the field Hamiltonian, which coincides with the fixed-frequency reference of the squeezing formalism and lies at $|\Hc|/2k$ from adiabatic states. In the squeezing-formalism chart the least-squeezing reference loses stability exactly at Hubble crossing. In de Sitter space the relative squeezing of the Bunch--Davies state is given in closed form at all times, and the least-squeezing references of the conformal charts are located relative to the benchmark of~\cite{PRD}.
\item \emph{Periodic systems} (Section~\ref{sec:floquet}). Applied to the monodromy, the construction gives exactly periodic vacua in stability bands, and in instability bands it identifies the Floquet exponent as the minimal squeezing per period.
\end{enumerate}

The variational problem in (i) is an instance of a classical one. The squeezing power differs from the norm $\Tr(F^\dagger F)$ of the generator by the invariant $\Tr F^2$ (Remark~\ref{rem:KN}), so minimizing it over vacua is the same as minimizing the norm of $F$ over its adjoint orbit. This is the problem solved by Kempf and Ness for complex reductive groups~\cite{KN} and by Richardson and Slodowy for real ones~\cite{RS}: minimizers exist exactly on closed orbits, which for the adjoint action are the orbits of semisimple elements, and they form a single orbit of the maximal compact subgroup. Theorems~\ref{thm:existence} and~\ref{thm:structure} are this result for $\Sp(2n,\R)$. We prove them directly, because the proofs are short and produce the explicit bound and minimizers that the applications need. The minimal sets of isometries of nonpositively curved spaces are also classical~\cite{Eberlein}, and the one-mode picture, in which quadratic flows act on the Poincar\'e disc as elliptic, parabolic or hyperbolic motions, is described in~\cite{CFT}. The Lyapunov exponents that set the minimal squeezing also set the rate of entanglement production by unstable quadratic Hamiltonians~\cite{BHY18,HBMR}. What is new here is the reading of these results as statements about squeezing, the characterization of a unique reference by strong stability, the dynamics of the least-squeezing set, and the consequences for changes of chart, for Fock representations and for cosmological perturbations. Section~\ref{sec:discussion} discusses what least squeezing does and does not provide. The appendices collect one-mode formulas and the de Sitter computations. Every closed form and every number in the paper is checked by the accompanying scripts.

\section{Vacua and the squeezing power}\label{sec:setting}

We follow the conventions of~\cite{RV}. The phase space $(\Gamma,\Om)$ has dimension $2n$ and canonical coordinates $x=(q,p)$, with $\Om=\sum_i\dd p_i\wedge\dd q^i$ and Poisson matrix $\Pi=\Om^{-1}=\bigl(\begin{smallmatrix}0&\bm{1}\\-\bm{1}&0\end{smallmatrix}\bigr)$ in blocks. A quadratic Hamiltonian $H=\frac12x^{\rm T}Mx$, with $M$ symmetric, generates $\dot x=Fx$ with $F=\Pi M$, so that $\dot q=\partial H/\partial p$. A vacuum is specified by an $\Om$-compatible complex structure $J$, equivalently a positive compatible metric $g(u,v)=\Om(Ju,v)$, whose matrix is $g=-\Om J=\Pi J$, and its covariance is $V=\frac\hbar2g^{-1}$. For $F\in\spl(\Gamma,\Om)$ we write
\begin{equation}\label{eq:dagger}
F^\dagger=g^{-1}F^{\rm T}g=JFJ ,
\end{equation}
where the second equality is obtained using that $F^{\rm T}\Om+\Om F=0$. The vacua form the Siegel space $\Sn\cong\Sp(2n,\R)/U(n)$, with the intrinsic metric $\dd s^2=\frac1{16}\Tr[(g^{-1}\dd g)^2]$, a Riemannian symmetric space of nonpositive curvature. Two vacua $g_0,g$ have relative squeezing parameters $r_i\ge0$, defined by the eigenvalues $e^{\pm2r_i}$ of $g_0^{-1}g$, and they lie at distance $d=(\frac12\sum_ir_i^2)^{1/2}$~\cite{RV,Siegel}. For one mode $d=r/\sqrt2$, and we report one-mode distances in units of $r$.

A symplectic map $S$ acts on vacua by $S\cdot J=SJS^{-1}$, that is, $S\cdot g=S^{-\rm T}gS^{-1}$. The stabilizer of $J$ is the unitary group $U(J)$, with Lie algebra $\mathfrak k_J=\{X\in\spl:[X,J]=0\}$, and
\begin{equation}
\spl(\Gamma,\Om)=\mathfrak k_J\oplus\mathfrak p_J,\qquad \mathfrak p_J=\{X\in\spl:XJ=-JX\}
\end{equation}
is the corresponding Cartan decomposition. Elements of $\mathfrak k_J$ are $g$-skew, and elements of $\mathfrak p_J$ are $g$-self-adjoint. The geodesics of $\Sn$ through $J$ are $s\mapsto e^{sY}\cdot J$, with $Y\in\mathfrak p_J$.

A quadratic Hamiltonian, possibly time dependent, generates $\dot x=Fx$ with $F(t)\in\spl(\Gamma,\Om)$. Relative to a reference $J$ the generator splits as
\begin{equation}\label{eq:split}
F=F_\rot+F_\sq,\qquad F_\rot=\tfrac12(F-F^\dagger)\in\mathfrak k_J,\qquad F_\sq=\tfrac12(F+F^\dagger)\in\mathfrak p_J .
\end{equation}
This is the metric form of the split of a quadratic Hamiltonian into number-preserving and pair-creating terms. $F_\sq$ is $g$-self-adjoint, with eigenvalues in pairs $\pm\sigma_j$, $\sigma_j\ge0$. The relative squeezing between an evolving state and a fixed reference changes at most at the rate $\sigma_{\max}$~\cite{RV}. The same quantities describe what the dynamics does to the reference itself.

\begin{lemma}\label{lem:speed}
Let $J_t=e^{tF}\cdot J$. The relative squeezing parameters of $(J,J_t)$ are $r_j(t)=\sigma_jt+O(t^2)$, and the speed of $J_t$ in $\Sn$ at $t=0$ is $(\frac12\Phi)^{1/2}$, where
\begin{equation}\label{eq:Phi}
\Phi(F,J)=\sum_{j=1}^n\sigma_j^2=\tfrac12\Tr F_\sq^2 .
\end{equation}
\end{lemma}

\begin{proof}
$g_t=e^{-tF^{\rm T}}ge^{-tF}$, together with Eq.~\eqref{eq:dagger}, gives $g^{-1}g_t=1-t(F^\dagger+F)+O(t^2)=1-2tF_\sq+O(t^2)$, whose eigenvalues are $e^{\mp2\sigma_jt}+O(t^2)$. Hence, $r_j(t)=\sigma_jt+O(t^2)$. Since $\left(\frac{\dd s}{\dd t}\right)^{2}\big\vert_{t=0}=\frac1{16}\Tr[(g^{-1}\dot{g_{t}}\vert_{t=0})^2]$ and $g^{-1}\dot{g_{t}}\vert_{t=0}=-2F_{\sq}$, it follows that the speed is
$\tfrac12[\Tr(F_\sq^2)]^{1/2}=\left(\frac12\Phi\right)^{1/2}$.
\end{proof}

\begin{definition}
$\Phi(F,J)$ is the \emph{squeezing power} of $F$ at $J$. A \emph{least-squeezing reference} for $F$ is a minimizer of $\Phi(F,\cdot)$ on $\Sn$. We write $\Min(F)$ for the set of them.
\end{definition}

Both $\Phi$ and $\Min$ are equivariant: $\Phi(SFS^{-1},S\cdot J)=\Phi(F,J)$ and $\Min(SFS^{-1})=S\cdot\Min(F)$ for $S\in\Sp(\Gamma,\Om)$. Moreover $\Phi(F,e^{sY}\cdot J)=\Phi(e^{-sY}Fe^{sY},J)$, which is how we compute along geodesics. Since $\Phi(-F,J)=\Phi(F,J)$, nothing below depends on the sign convention for $F$.

\begin{remark}[Kempf--Ness form]\label{rem:KN}
With $K=F_\rot$ and $P=F_\sq$, one has $\Tr F^2=\Tr K^2+\Tr P^2$ and $\Tr F^\dagger F=\Tr P^2-\Tr K^2$, because $\Tr(KP)=0$. Hence
\begin{equation}\label{eq:KN}
\|F\|_J^2:=\Tr F^\dagger F=4\,\Phi(F,J)-\Tr F^2 ,
\end{equation}
and $\Tr F^2$ does not depend on $J$. By equivariance, $4\Phi(F,S\cdot J_0)-\Tr F^2=\|S^{-1}FS\|_{J_0}^2$ is the norm of the conjugates of $F$ with respect to a fixed $J_0$. Least-squeezing references are therefore the minimal vectors of the adjoint action of $\Sp(2n,\R)$ in the sense of Kempf--Ness and Richardson--Slodowy~\cite{KN,RS}, transported to $\Sn$.
\end{remark}

\section{The variational problem}\label{sec:variational}

Every $F\in\spl(\Gamma,\Om)$ has a unique additive Jordan decomposition
\begin{equation}
F=F_e+F_h+F_n
\end{equation}
into commuting elliptic, hyperbolic, and nilpotent elements of $\spl(\Gamma,\Om)$, respectively: $F_e$ is semisimple with purely imaginary eigenvalues, $F_h$ is semisimple with real eigenvalues, and $F_n$ is nilpotent. They are polynomials in $F$. The eigenvalues of $F$ come in quadruples $\pm\lambda\pm i\omega$. Let $\lambda_1,\dots,\lambda_n\ge0$ be their real parts, one per pair, counted with multiplicity, and
\begin{equation}
\Lambda(F)=\sum_{i=1}^n\lambda_i^2=\tfrac12\sum_{\mu\in\spec F}(\Re\mu)^2,\qquad \lambda_{\max}=\max_i\lambda_i .
\end{equation}
The $\lambda_i$ are the Lyapunov exponents of the flow of $F$.

\begin{theorem}[Lower bound]\label{thm:bound}
For every vacuum $J$,
\begin{equation}\label{eq:bound}
\Phi(F,J)\ge\Lambda(F),\qquad \sigma_{\max}(F,J)\ge\lambda_{\max}.
\end{equation}
Equality in the first holds if and only if $[F_\rot,F_\sq]=0$, that is, if and only if $F$ is normal with respect to $g$. Equivalently, $F_n=0$, $J$ commutes with $F_e$ and $J$ anticommutes with $F_h$. In that case $F_\rot=F_e$ and $F_\sq=F_h$.
\end{theorem}

\begin{proof}
Extend $g$ to a Hermitian product on $\Gamma\otimes\C$ and write $F=U(D+N)U^*$ in Schur form with $U$ unitary, $D=\diag(\mu_{1},\dots, \mu_{2n})$ and $N$ strictly upper triangular. Then $F_\sq=\frac12(F+F^\dagger)=U\bigl(\Re D+\frac12(N+N^*)\bigr)U^*$. The diagonal and off-diagonal parts are orthogonal, so
\begin{equation}\label{eq:schur}
\Tr F_\sq^2=\sum_{\mu\in\spec F}(\Re\mu)^2+\tfrac12\Tr N^*N\ \ge\ 2\Lambda(F),
\end{equation}
a refinement of Schur's inequality~\cite{HornJohnson}; through~\eqref{eq:KN} it is equivalent to Schur's inequality $\Tr F^\dagger F\ge\sum_\mu|\mu|^2$ itself. The bound on $\sigma_{\max}$ follows because the numerical range of $F$ contains its eigenvalues, and $\sigma_{\max}$ is the largest real part of that range.

Equality in~\eqref{eq:schur} holds if and only if $N=0$, that is, $F$ is $g$-normal. With $K=F_\rot$ and $P=F_\sq$, $FF^\dagger-F^\dagger F=(K+P)(P-K)-(P-K)(K+P)=2[K,P]$. A normal $F$ is semisimple ($F_n=0$), and its commuting skew and self-adjoint parts are simultaneously diagonalizable. On a joint eigenvector, $K$ acts by the imaginary part and $P$ by the real part of the eigenvalue of $F$. Hence $K=F_e$ and $P=F_h$, so $J$ commutes with $F_e$ and anticommutes with $F_h$. Conversely, if $F_n=0$, $[J,F_e]=0$ and $\{J,F_h\}=0$, then $F_e\in\mathfrak k_J$ and $F_h\in\mathfrak p_J$, so $F_\rot=F_e$ and $F_\sq=F_h$, which commute.
\end{proof}

\begin{theorem}[Existence]\label{thm:existence}
$\inf_J\Phi(F,J)=\Lambda(F)$ for every $F\in\spl(\Gamma,\Om)$. The infimum is attained if and only if $F$ is semisimple.
\end{theorem}

\begin{proof}
Let $F$ be semisimple. It lies in a Cartan subalgebra of $\spl(\Gamma,\Om)$, and every Cartan subalgebra is conjugate to one that is stable under a given Cartan involution~\cite[Ch.~VI]{Knapp}. The Cartan involutions of $\spl(\Gamma,\Om)$ are $\theta_J(X)=JXJ^{-1}=-X^\dagger$ for compatible $J$. So there is a $J$ for which $F$ lies in a $\theta_J$-stable Cartan subalgebra; such a subalgebra is abelian and splits into its $\mathfrak k_J$ and $\mathfrak p_J$ parts, so $F_\rot$ and $F_\sq$ commute. By Theorem~\ref{thm:bound}, $\Phi(F,J)=\Lambda(F)$.

Now let $F_n\neq0$ and $F_s=F_e+F_h$. The centralizer $\mathfrak z(F_s)$ of $F_s$ in $\spl(\Gamma,\Om)$ is reductive, and the nilpotent element $F_n$ lies in its derived algebra, so by the Jacobson--Morozov theorem~\cite{CollingwoodMcGovern} there is $H\in[\mathfrak z(F_s),\mathfrak z(F_s)]\subset\mathfrak z(F_s)$ with $[H,F_n]=2F_n$. Then $e^{-tH}Fe^{tH}=F_s+e^{-2t}F_n$. Choose $J\in\Min(F_s)$, which exists by the first part. By equivariance and continuity of $\Phi(\cdot,J)$, $\Phi(F,e^{tH}\cdot J)=\Phi(F_s+e^{-2t}F_n,J)\to\Phi(F_s,J)=\Lambda(F_s)=\Lambda(F)$ as $t\to\infty$, since $F$ and $F_s$ share the same eigenvalues. The infimum is not attained, because a $g$-normal operator has no nilpotent part.
\end{proof}

The structure of the minimizing set follows from a convexity identity.

\begin{lemma}[Convexity]\label{lem:convex}
Let $Y\in\mathfrak p_J$ and $f(s)=\Phi(F,e^{sY}\cdot J)$. Then
\begin{equation}\label{eq:convex}
f''(0)=\|[Y,F_\rot]\|^2+\|[Y,F_\sq]\|^2,\qquad \|A\|^2=\Tr A^\dagger A ,
\end{equation}
where $F_\rot,F_\sq$ refer to $J$. In particular $\Phi(F,\cdot)$ is convex along every geodesic of $\Sn$.
\end{lemma}

\begin{proof}
Write $f(s)=\frac12\Tr[\pi(G_s)^2]$, with $G_s=e^{-sY}Fe^{sY}$ and $\pi$ the projection onto $\mathfrak p_J$. Then $G_0'=-[Y,F]$ and $G_0''=[Y,[Y,F]]$, so
\[
f''(0)=\Tr\bigl[\pi([Y,F])^2\bigr]+\Tr\bigl[F_\sq\,[Y,[Y,F]]\bigr],
\]
using that $\Tr(PK)=0$ for $P\in\mathfrak p_J$ and $K\in\mathfrak k_J$. Since $[\mathfrak p_J,\mathfrak k_J]\subset\mathfrak p_J$ and $[\mathfrak p_J,\mathfrak p_J]\subset\mathfrak k_J$, we have $\pi([Y,F])=[Y,F_\rot]$, whose square has trace $\|[Y,F_\rot]\|^2$. For the second term, $\Tr(A[B,C])=\Tr([A,B]C)$ gives
\[
\Tr\bigl(F_\sq[Y,[Y,F]]\bigr)=-\Tr\bigl([Y,F_\sq]\,[Y,F_\rot]\bigr)-\Tr\bigl([Y,F_\sq]^2\bigr)=\|[Y,F_\sq]\|^2 ,
\]
because $[Y,F_\sq]\in\mathfrak k_J$ is $g$-skew and $[Y,F_\rot]\in\mathfrak p_J$. By homogeneity of $\Sn$ the same holds at every point of every geodesic.
\end{proof}

Let $Z(F)$ denote the centralizer of $F$ in $\Sp(\Gamma,\Om)$, a closed Lie subgroup with identity component $Z(F)^0$ and Lie algebra $\mathfrak{z}(F)$. 

\begin{theorem}[Structure of the minimizing set]\label{thm:structure}
Let $F$ be semisimple and $J_*\in\Min(F)$. Then
\begin{equation}\label{eq:minset}
\Min(F)=\exp\bigl(\mathfrak z(F)\cap\mathfrak p_{J_*}\bigr)\cdot J_*=Z(F)\cdot J_* .
\end{equation}
$\Min(F)$ is a totally geodesic submanifold of $\Sn$ of dimension $\dim(\mathfrak z(F)\cap\mathfrak p_{J_*})$. It is a single point if and only if the identity component of $Z(F)$ is compact.
\end{theorem}

\begin{proof}
By equivariance, $Z(F)$ preserves $\Phi(F,\cdot)$, so $Z(F)\cdot J_*\subset\Min(F)$. Conversely, let $J_1\in\Min(F)$ and write $J_1=e^Y\cdot J_*$ with $Y\in\mathfrak p_{J_*}$. Along the geodesic $J_s=e^{sY}\cdot J_*$, $s\in[0,1]$, the convex function $f(s)=\Phi(F,J_s)$ takes its minimum at both ends, so it is constant, and $f''(0)=0$. By~\eqref{eq:convex}, $[Y,F_\rot]=[Y,F_\sq]=0$, so $[Y,F]=0$ and $Y\in\mathfrak z(F)\cap\mathfrak p_{J_*}$. This proves~\eqref{eq:minset}.

By Theorem~\ref{thm:bound}, $\theta_*(X)=J_*XJ_*^{-1}$ satisfies $\theta_*(F_e)=F_e$ and $\theta_*(F_h)=-F_h$. Since $\mathfrak z(F)=\mathfrak z(F_e)\cap\mathfrak z(F_h)$, the subalgebra $\mathfrak z(F)$ is $\theta_*$-stable and splits as $(\mathfrak z\cap\mathfrak k_{J_*})\oplus(\mathfrak z\cap\mathfrak p_{J_*})$. The second summand is a Lie triple system, so its exponential image through $J_*$ is a totally geodesic submanifold of dimension $\dim(\mathfrak z(F)\cap\mathfrak p_{J_*})$. If $\mathfrak z\cap\mathfrak p_{J_*}\neq0$, it contains a nonzero $g_*$-self-adjoint $Y$, and $e^{sY}$ is unbounded, so $Z(F)^0$ is not compact. If $\mathfrak z\cap\mathfrak p_{J_*}=0$, then $Z(F)^0 \subset U(J_*)$ is compact.
\end{proof}

Through Remark~\ref{rem:KN}, Theorems~\ref{thm:existence} and~\ref{thm:structure} are the theorem of Richardson and Slodowy~\cite{RS} for the adjoint representation: $\Sp(2n,\R)\cdot F$ meets the minimal vectors if and only if it is closed, that is, if and only if $F$ is semisimple, and the minimal vectors in it form one orbit of $U(n)$, which on $\Sn$ is the statement $\Min(F)=Z(F)\cdot J_*$. The non-semisimple case of Theorem~\ref{thm:existence} is the statement that the closure of the orbit of $F$ contains the closed orbit of $F_s$.

\begin{corollary}\label{cor:cases}
\leavevmode
\begin{enumerate}[(a)]
\item If the Hamiltonian is positive definite, $\Min(F)$ consists of its ground state alone.
\item Let $F$ be elliptic and semisimple, with normal frequencies $\omega_1,\dots,\omega_n$ carrying the sign of their Krein signature~\cite{Arnold,YS}. Then $\Min(F)$ is the set of vacua commuting with $F$. It is a single point if and only if $\omega_i+\omega_j\neq0$ for all $i,j$, including $i=j$.
\item If $F$ is semisimple with $F_h\neq0$, every least-squeezing reference is squeezed by the flow at the rates $\lambda_1,\dots,\lambda_n$, and $\dim\Min(F)\ge1$. For one mode, $\Min(F)$ is the orbit of the flow through any one of its points, a geodesic of $\Sn$.
\item If $F_n\neq0$, there is no least-squeezing reference.
\item $\Min(F)$ is a single point if and only if $F$ is strongly stable, that is, if and only if every generator in a neighbourhood of $F$ in $\spl(\Gamma,\Om)$ has bounded flow.
\end{enumerate}
\end{corollary}

\begin{proof}
(a) $Z(F)$ preserves the positive quadratic form $H$, so it is compact; and the vacuum of $H$ commutes with $F$. (b) $\Lambda(F)=0$, and $\Phi(F,J)=0$ exactly when $F_\sq=0$, that is, when $[F,J]=0$. The complexification of $\Gamma$ splits into the eigenspaces of $F$. On the eigenspace of $i\omega$, $\omega>0$, the Hermitian form $i\Om(\bar x,y)$ has signature $(p_\omega,q_\omega)$, the numbers of normal modes of signed frequency $\omega$ and $-\omega$; with our conventions it is positive on the normal modes of a positive Hamiltonian. The centralizer is the product of the groups $U(p_\omega,q_\omega)$ over $\omega>0$, together with a symplectic group if $0$ is an eigenvalue. It is compact exactly when no $p_\omega$ and $q_\omega$ are both nonzero and no frequency vanishes, that is, when no two signed frequencies add to zero. (c) At $J\in\Min(F)$, $F_\sq=F_h$, whose eigenvalues are $\pm\lambda_i$. Since $e^{sF_h}\in Z(F)^0$ is unbounded, $Z(F)^0$ is not compact. For one mode $Z(F)=\{\pm e^{sF}\}$. (d) is Theorem~\ref{thm:existence}. (e) By (b)--(d), $\Min(F)$ is a single point exactly when $F$ is elliptic, semisimple and no two signed frequencies add to zero. By the theorem of Krein and of Gel'fand and Lidskii~\cite{YS,Arnold}, these are exactly the strongly stable generators: on each eigenspace of $F$ the Krein form must be definite, which excludes both a vanishing frequency and a coincidence of $\omega$ and $-\omega$.
\end{proof}

\begin{table}[t]
\centering\small
\renewcommand{\arraystretch}{1.3}
\begin{tabular}{@{}>{\raggedright\arraybackslash}p{0.2\textwidth}>{\raggedright\arraybackslash}p{0.31\textwidth}>{\raggedright\arraybackslash}p{0.13\textwidth}>{\raggedright\arraybackslash}p{0.26\textwidth}@{}}
\toprule
Generator & Least-squeezing references & $\min\Phi$ & Examples \\
\midrule
$H>0$ & The ground state & $0$ & Oscillator; sub-Hubble mode \\
Elliptic, $H$ indefinite & A point if the flow is strongly stable ($\omega_i+\omega_j\neq0$ for all signed frequencies); otherwise a family of positive dimension & $0$ & $\omega_1a_1^\dagger a_1-\omega_2a_2^\dagger a_2$: a point if $\omega_1\neq\omega_2$, a disc if $\omega_1=\omega_2$ \\
$F_h\neq0$, $F_n=0$ & An orbit of $Z(F)$ of positive dimension; for one mode, a flow orbit & $\sum_i\lambda_i^2$ & Inverted oscillator; super-Hubble mode \\
$F_n\neq0$ & None & $\Lambda(F)$, not attained & Free particle; mode at a turning point \\
\bottomrule
\end{tabular}
\caption{Least-squeezing references by type of generator (Theorems~\ref{thm:bound}--\ref{thm:structure} and Corollary~\ref{cor:cases}).}
\label{tab:types}
\end{table}

Table~\ref{tab:types} summarizes the cases. Least squeezing extends the ground-state prescription: where a ground state exists it is the unique minimizer. By (e), uniqueness extends somewhat further, to stable Hamiltonians that are not positive but whose stability survives every small perturbation; the indefinite pair $\omega_1a_1^\dagger a_1-\omega_2a_2^\dagger a_2$ with $\omega_1\neq\omega_2$ has a unique least-squeezing reference, the vacuum of the positive Hamiltonian $\omega_1a_1^\dagger a_1+\omega_2a_2^\dagger a_2$ that commutes with it. For an unstable flow no reference escapes squeezing. The minimal squeezing power is the sum of the squared Lyapunov exponents. For one mode the least-squeezing references are the images of one another under the flow, so the only ambiguity is the choice of a time origin. At a transition between stability and instability the generator acquires a nilpotent part and no least-squeezing reference exists. As the transition is approached from either side, the least-squeezing sets leave every compact subset of $\Sn$: a limit point $J$ would satisfy $\Phi(F,J)=\lim\Lambda(F_\epsilon)=\Lambda(F)$, which Theorem~\ref{thm:existence} excludes. For one mode they run to the boundary point fixed by the flow (Figure~\ref{fig:disk}(b)).

\section{Dynamics of a fixed or slowly varying generator}\label{sec:dynamics}

Let $\operatorname{dist}$ denote the distance from a vacuum to a subset of $\Sn$, measured with the $\Sp(\Gamma,\Om)$-invariant distance $d$ of Section~\ref{sec:setting}.

\begin{proposition}\label{prop:conserved}
For a time-independent generator, $e^{tF}$ maps $\Min(F)$ to itself, and $\operatorname{dist}(e^{tF}\cdot J,\Min(F))$ does not depend on $t$.
\end{proposition}

\begin{proof}
$e^{tF}\in Z(F)$ acts on $\Sn$ by isometries and preserves $\Min(F)$.
\end{proof}

\begin{figure}[t]
\centering
\includegraphics[width=\textwidth]{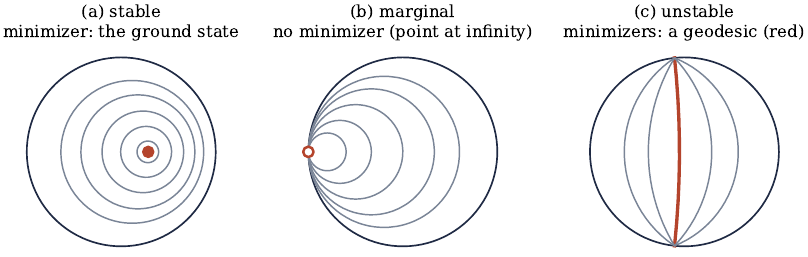}
\caption{One mode, in the Poincar\'e disc model of $\mathcal S_1$. Grey curves are orbits of the flow; least-squeezing references are in red. (a) Oscillator: circles about the ground state. (b) Free particle: horocycles; $\Phi$ tends to its infimum only at the boundary point. (c) Inverted oscillator: the least-squeezing references form a geodesic, and every other orbit stays at constant distance from it.}
\label{fig:disk}
\end{figure}

For one mode, $\mathcal{S}_{1}$ is the hyperbolic plane, and Proposition~\ref{prop:conserved} has a simple picture (Figure~\ref{fig:disk}). The orbits of an elliptic flow are circles about the ground state. Those of a hyperbolic flow are hypercycles about the axis formed by $\Min(F)$, and those of a parabolic flow are horocycles~\cite{CFT}. In the elliptic case Proposition~\ref{prop:conserved} is the familiar conservation of squeezing relative to the ground state. In the hyperbolic case it says that a state never approaches the least-squeezing axis and never recedes from it. Measured from a fixed reference, its squeezing grows asymptotically like $\lambda t$. Measured from the axis, it is constant.

For slowly varying generators the two cases differ, and for one mode the difference can be read off from two exact identities.

\begin{proposition}\label{prop:adiabatic}
Let $n=1$, $\hbar=1$, and let $V(t)$ be the covariance of a state evolving under a time-dependent Hamiltonian.
\begin{enumerate}[(a)]
\item For $H=\frac12(p^2+\omega^2q^2)$, $\omega(t)>0$, the relative squeezing $r$ with respect to the instantaneous ground state $\diag(\omega,1/\omega)$ satisfies
\begin{equation}\label{eq:adell}
\frac{\dd}{\dd t}\cosh2r=\frac{\dot\omega}{\omega}\Bigl(\omega V_{qq}-\frac{V_{pp}}{\omega}\Bigr).
\end{equation}
At constant $\omega$ the vector $(\omega V_{qq}-V_{pp}/\omega,\,2V_{qp})$ rotates with angular frequency $2\omega$ on the circle of radius $\sinh2r$.
\item For $H=\frac12(p^2-\lambda^2q^2)$, $\lambda(t)>0$, let $c=(V_{pp}-\lambda^2V_{qq})/\lambda$, so that $|c|=\sinh2r_\perp$, with $r_\perp$ the distance to the instantaneous least-squeezing axis, and let $\cosh2\rho=\lambda V_{qq}+V_{pp}/\lambda$, with $\rho$ the relative squeezing with respect to the point $\diag(\lambda,1/\lambda)$ of the axis. Then
\begin{equation}\label{eq:adhyp}
\dot c=-\frac{\dot\lambda}{\lambda}\cosh2\rho .
\end{equation}
At constant $\lambda$, $c$ is conserved and $\cosh2\rho(t)=\cosh2r_\perp\cosh2\lambda(t-t_0)$ for some $t_0$.
\end{enumerate}
\end{proposition}

\begin{proof}
The covariance obeys $\dot V=FV+VF^{\rm T}$. In case (a) this gives $\dot V_{qq}=2V_{qp}$ and $\dot V_{pp}=-2\omega^2V_{qp}$, and~\eqref{eq:adell} follows from $\cosh2r=\omega V_{qq}+V_{pp}/\omega$ (Appendix~\ref{app:onemode}); the terms in $V_{qp}$ cancel. With $u=\omega V_{qq}-V_{pp}/\omega$ and $w=2V_{qp}$, at constant $\omega$ one has $\dot u=2\omega w$ and $\dot w=-2\omega u$, while $u^2+w^2=\cosh^22r-4\det V=\sinh^22r$. In case (b), $\dot V_{qq}=2V_{qp}$, $\dot V_{pp}=2\lambda^2V_{qp}$, and the terms in $V_{qp}$ again cancel in $\dot c$, leaving~\eqref{eq:adhyp}. The identification $|c|=\sinh2r_\perp$ is Eq.~\eqref{eq:axisdist}. At constant $\lambda$, $(\cosh2\rho,2V_{qp})$ obeys $\frac{\dd}{\dd t}\cosh2\rho=2\lambda(2V_{qp})$ and $\frac{\dd}{\dd t}(2V_{qp})=2\lambda\cosh2\rho$, with $\cosh^22\rho-4V_{qp}^2=1+c^2=\cosh^22r_\perp$.
\end{proof}

In the elliptic case the right-hand side of~\eqref{eq:adell} oscillates with frequency $2\omega$ and zero mean. For a generator that varies on a time scale $1/\epsilon$ (with $0<\epsilon\ll 1$), an integration by parts shows that $\cosh2r$ changes by $O(\epsilon)$ over times of order $1/\epsilon$: distance to the instantaneous ground state is an adiabatic invariant, the metric form of the adiabatic invariance of particle number~\cite{Parker}. In the hyperbolic case the right-hand side of~\eqref{eq:adhyp} has the sign of $-\dot\lambda$ and grows exponentially along the flow. A state that starts on the axis at $t=0$ has, to first order in $\dot\lambda$,
\begin{equation}\label{eq:adest}
\sinh2r_\perp(t)\simeq\frac{|\dot\lambda|}{2\lambda^2}\sinh2\lambda t .
\end{equation}
The limits $\dot\lambda\to0$ and $t\to\infty$ do not commute, and distance to the instantaneous least-squeezing set is not an adiabatic invariant. Numerically, with $\omega(t)=1+\frac12\sin\epsilon t$ on $[0,1/\epsilon]$, a state that starts in the instantaneous ground state ends at $r=1.9\times10^{-2}$, $5.7\times10^{-3}$ and $1.8\times10^{-3}$ for $\epsilon=0.2$, $0.05$ and $0.0125$. With $\lambda(t)=0.7(1+\frac12\sin\epsilon t)$, a state that starts on the instantaneous axis has $r_\perp=3.24$, $2.36$ and $1.54$ at $t=6$ for the same values of $\epsilon$, although for the smallest one $\lambda$ changes by less than $4\%$. Each reduction of $\epsilon$ by a factor $4$ lowers $r_\perp$ by roughly $0.8$, close to the $\frac12\ln4\simeq0.7$ that~\eqref{eq:adest} predicts, and at $\epsilon=0.0125$ the estimate~\eqref{eq:adest} for $\sinh2r_\perp$ is within $10\%$ of the exact value. The state runs out along the axis, where a small motion of the endpoints of the axis produces a large displacement. Unstable modes thus keep a memory of the history of their generator that stable modes do not.

\section{Changes of canonical chart}\label{sec:charts}

A time-dependent canonical transformation $x\mapsto T(t)x$ changes the generator by an inhomogeneous term~\cite{RV,GV},
\begin{equation}\label{eq:chart}
\tilde F=TFT^{-1}+\dot TT^{-1}=T\bigl(F+T^{-1}\dot T\bigr)T^{-1}.
\end{equation}
By equivariance of $\Min$ we obtain the following.

\begin{proposition}\label{prop:MC}
The least-squeezing references of the new chart, pulled back to the old one, are those of $F+T^{-1}\dot T$:
\begin{equation}
T^{-1}\cdot\Min(\tilde F)=\Min\bigl(F+T^{-1}\dot T\bigr).
\end{equation}
\end{proposition}

The chart enters only through its Maurer--Cartan form $T^{-1}\dot T$. For one mode with $H=\frac12(p^2+\omega^2q^2)$, the two basic changes of chart give the following explicit results.

\begin{proposition}\label{prop:onemode}
\leavevmode
\begin{enumerate}[(a)]
\item For a momentum redefinition $\tilde p=p-f(t)q$, with $\omega^2+\dot f>0$, the least-squeezing reference of the new chart is, in the old variables, the ground state of frequency $(\omega^2+\dot f)^{1/2}$. The function $f$ itself does not enter.
\item For a rescaling $\tilde q=s(t)q$, $\tilde p=p/s(t)$, with $\omega^2>(\dot s/s)^2$, it is the vacuum of metric
\begin{equation}
g=\frac{1}{\sqrt{\omega^2-(\dot s/s)^2}}\begin{pmatrix}\omega^2&\dot s/s\\ \dot s/s&1\end{pmatrix}.
\end{equation}
\end{enumerate}
\end{proposition}

\begin{proof}
For one mode with determinant of the Hessian $M$ positive, the least-squeezing reference of $F=\Pi M$ is the vacuum of metric $M/\sqrt{\det M}$, the ground state of the quadratic form $M$ (Appendix~\ref{app:onemode}). (a) $T^{-1}\dot T=\bigl(\begin{smallmatrix}0&0\\-\dot f&0\end{smallmatrix}\bigr)$, so $F+T^{-1}\dot T=\bigl(\begin{smallmatrix}0&1\\-(\omega^2+\dot{f})&0\end{smallmatrix}\bigr)=\Pi \bigl(\begin{smallmatrix} \omega^{2}+\dot{f}&0\\0&1\end{smallmatrix}\bigr)$ is the generator of $\frac12[p^2+(\omega^2+\dot f)q^2]$. (b) $T^{-1}\dot T=\diag(\dot s/s,-\dot s/s)$, and the Hessian of $F+T^{-1}\dot T$ is $\bigl(\begin{smallmatrix}\omega^2&\dot s/s\\\dot s/s&1\end{smallmatrix}\bigr)$.
\end{proof}

The relative squeezing $r$ between $g$ and the reference $g_0=\diag(\omega,1/\omega)$, given by $\cosh 2r=\tfrac12\Tr(g_0^{-1}g)$ (Eq.~\eqref{eq:mink}), satisfies $\cosh 2r=(\omega+\dot f/2\omega)/\sqrt{\omega^2+\dot f}$ and $\cosh 2r=\omega/\sqrt{\omega^2-(\dot s/s)^2}$ in cases~(a) and~(b), respectively.

\begin{corollary}\label{cor:uv}
For $\omega\to\infty$, the least-squeezing references of the two charts differ by
\begin{equation}\label{eq:uvcharts}
\begin{aligned}
r&=\frac{|\dot f|}{4\omega^2}\bigl(1+O(\omega^{-2})\bigr)&&\text{(momentum redefinition)},\\
r&=\frac{|\dot s/s|}{2\omega}\bigl(1+O(\omega^{-2})\bigr)&&\text{(rescaling)}.
\end{aligned}
\end{equation}
For the momentum redefinition, the fixed-frequency references, that is the vacua of $\frac12(p^2+\omega^2q^2)$ and of $\frac12(\tilde p^2+\omega^2q^2)$, differ by $\sinh r=|f|/2\omega$, as in~\cite[Eq.~(6.9)]{GV}.
\end{corollary}

For a field on a torus $T^d$, these estimates apply mode by mode for nonzero $\mathbf{k}\in\mathbb{Z}^d$ with $k=|\mathbf{k}|$ and $\omega_k\simeq k$, and unitary implementability is equivalent to $\sum_{\mathbf{k}\neq0}r_k^2<\infty$~\cite{Shale,RV}. The criterion depends only on large $k$, so neither the zero mode nor the finitely many modes for which the conditions of Proposition~\ref{prop:onemode} fail affect it. Since $\sum_{\mathbf{k}\neq 0}k^{-4}<\infty$ for $d\le3$ while $\sum_{\mathbf{k}\neq 0}k^{-2}$ diverges for $d\ge2$, we obtain the following.

\begin{corollary}\label{cor:fock}
Let $f$, $\dot f$ and $\dot s/s$ be independent of $k$. For $d\le3$, the least-squeezing references of two charts related by a momentum redefinition define, at each time, unitarily equivalent Fock representations. For $d\ge2$, the fixed-frequency references of such charts do not, at any time at which $f\neq0$, and neither do the least-squeezing references of charts related by a rescaling of the field, at any time at which $\dot s\neq0$.
\end{corollary}

For the two momenta conjugate to a rescaled field in a flat FLRW universe, which is the case $f=\Hc$ of Section~\ref{sec:cosmo}, the inequivalence of the fixed-frequency representations in three dimensions is established directly in~\cite{CMT}. Corollary~\ref{cor:fock} should be compared with the uniqueness results for Fock quantization in cosmology~\cite{CMV,CGCMV,CMV21}. Those results require an invariant complex structure and a unitary dynamics. They fix the scaling of the field, and among the transformations that add to the momentum a term linear in the field, they select the trivial one~\cite{CGCMV}. Corollary~\ref{cor:fock} concerns a different question, the representation selected at each time, and there least squeezing removes the momentum ambiguity but not the scaling ambiguity. Comparing references at different times requires an identification of phase spaces, and that remains chart dependent. In the chart $(\chi,p_\chi)$ of Section~\ref{sec:cosmo}, the least-squeezing references at two times differ by $r\simeq|\Delta(a''/a)|/4k^2$, which is square summable. In the chart $(\chi,\tilde p_\chi)$, with its own identification, they differ by $r\simeq|\Delta\Hc|/2k$, which is not. This is the same selection the uniqueness results make.

\section{Cosmological perturbations}\label{sec:cosmo}

Consider a massless scalar field $\varphi$ in a spatially flat FLRW background with scale factor $a(\eta)$ in conformal time, and write $\Hc=a'/a$ (i.e., $\Hc=aH$, with $H$ the Hubble parameter). Each Fourier mode of $\chi=a\varphi$ is a real canonical pair. The same analysis applies to the Mukhanov--Sasaki variable with $a$ replaced by $z$~\cite{MFB}. Following~\cite{GV,RV}, we use the two conformal charts, the $v$ and $u$ variables of~\cite{GV}, and compare them with the chart of the field itself.
\begin{itemize}
\item In the chart $(\chi,p_\chi)$, with $p_\chi=\chi'$, the Hamiltonian is $\frac12 (p_\chi^2+\omega^2\chi^2 )$ with $\omega^2=k^2-a''/a$. Its fixed-frequency reference, the vacuum of $\frac12(p_\chi^2+k^2\chi^2)$, is the vacuum that a radiation era beginning at that time would select.
\item In the chart $(\chi,\tilde p_\chi)$, with $\tilde p_\chi=p_\chi-\Hc\chi$, the Hamiltonian is $\frac12(\tilde p_\chi^2+k^2\chi^2)+\Hc\chi\tilde p_\chi$. Its fixed-frequency reference is that of the standard squeezing formalism~\cite{GS,AFJP}.
\item In the chart $(\varphi,\pi)$ of the field itself, with $\varphi=\chi/a$ and $\pi=a^2\varphi'=a\tilde p_\chi$, the Hamiltonian is $\frac12(\pi^2/a^2+a^2k^2\varphi^2)$. It is positive for every $k$, so by Corollary~\ref{cor:cases}(a) its least-squeezing reference is its ground state $g_H=\diag(a^2k,(a^2k)^{-1})$ at all times. This is the energy-form benchmark of the companion paper~\cite{PRD}. Pushed forward to $(\chi,\tilde p_\chi)$, it is $\diag(k,k^{-1})$, the fixed-frequency reference of the second chart.
\end{itemize}
The second chart is a momentum redefinition of the first with $f=\Hc$. By Proposition~\ref{prop:onemode}(a), its least-squeezing reference is the ground state of frequency $\tilde\omega$ in the variables $(\chi,p_\chi)$, with
\begin{equation}\label{eq:tildeomega}
\tilde\omega^2=\omega^2+\Hc'=k^2-\Hc^2 ,
\end{equation}
since $a''/a=\Hc'+\Hc^2$. In the squeezing-formalism chart, the least-squeezing reference therefore loses stability exactly at Hubble crossing, $k=aH$, in every FLRW background. In the chart $(\chi,p_\chi)$ it does so at $k^2=a''/a$. In the field chart it never does. The least-squeezing references of the field chart and of the squeezing-formalism chart, $g_H$ and $\diag(\tilde\omega,1/\tilde\omega)$ in the variables $(\chi,p_\chi)$, are related exactly by
\begin{equation}\label{eq:gHu}
\cosh2r=\frac{k}{\tilde\omega}=\frac{k}{\sqrt{k^2-\Hc^2}},\qquad\text{so that}\qquad r=\frac{|\Hc|}{2k}\bigl(1+O(k^{-2})\bigr),
\end{equation}
in every FLRW background and at every time before Hubble crossing. This is the rescaling estimate of Corollary~\ref{cor:uv} with $|\dot s/s|=|\Hc|$, since the field chart is the rescaling of the second by $s=1/a$. By Corollary~\ref{cor:fock}, on a three-torus the two define inequivalent Fock representations. The field chart has a ground state at all times, but it is the one chart of the three whose least-squeezing reference is not unitarily equivalent to adiabatic states.

\subsection{Ultraviolet behaviour in a general background}

An adiabatic state has mode function $\chi_k=e^{-i\int W}/\sqrt{2W}$, with $W=\omega+O(k^{-3})$ for adiabatic order two or higher~\cite{BirrellDavies}. Its covariance in $(\chi,p_\chi)$ is
\begin{equation}\label{eq:adcov}
V_{\chi\chi}=\frac{\hbar}{2W},\qquad V_{\chi p}=-\frac{\hbar W'}{4W^2},\qquad V_{pp}=\frac{\hbar W}2+\frac{\hbar W'^2}{8W^3}.
\end{equation}

\begin{proposition}\label{prop:frw}
For an adiabatic state of order two or higher, to leading order in $1/k$, the relative squeezing with respect to the four references is
\begin{equation}\label{eq:frw}
\begin{array}{lll}
\text{least squeezing, }(\chi,p_\chi): & r\simeq\dfrac{|(a''/a)'|}{8k^3}, &\qquad \text{fixed frequency, }(\chi,p_\chi):\ \ r\simeq\dfrac{|a''/a|}{4k^2},\\[12pt]
\text{least squeezing, }(\chi,\tilde p_\chi): & r\simeq\dfrac{|\Hc'|}{4k^2}, &\qquad \text{fixed frequency, }(\chi,\tilde p_\chi):\ \ r\simeq\dfrac{|\Hc|}{2k}.
\end{array}
\end{equation}
\end{proposition}

\begin{proof}
For a reference $\diag(w,1/w)$ and a covariance with $\det V=\hbar^2/4$, let $\alpha=wV_{\chi\chi}/\hbar$. Then
\begin{equation}\label{eq:sinh}
2\sinh^2r=\frac{(\alpha-\frac12)^2+V_{\chi p}^2/\hbar^2}{\alpha}
\end{equation}
(Appendix~\ref{app:onemode}). For $w=\omega$, $\alpha-\frac12=O(k^{-4})$, and the leading term is $V_{\chi p}^2/\hbar^2\simeq\omega'^2/16\omega^4$, so $r\simeq|\omega'|/4\omega^2=|(a''/a)'|/8\omega^3\simeq|(a''/a)'|/8k^3$. For $w=\tilde\omega$ and $w=k$, the leading term is $(\alpha-\frac12)^2$, with $\alpha-\frac12\simeq\frac12\ln(w/\omega)$, which gives $|\Hc'|/4k^2$ and $|a''/a|/4k^2$. The last entry is Corollary~\ref{cor:uv} with $f=\Hc$, combined with the triangle inequality and the entry for $w=k$.
\end{proof}

Since the least-squeezing reference $g_H$ of the field chart is the fixed-frequency reference of the chart $(\chi,\tilde p_\chi)$, adiabatic states lie at $r\simeq|\Hc|/2k$ from it, the last entry of~\eqref{eq:frw}, consistently with~\eqref{eq:gHu}. In power-law inflation with $a(\eta)\propto|\eta|^{-p}$, one has $|\Hc|/2k=p/(2k|\eta|)$, the ultraviolet Bogoliubov coefficient of $g_H$ found in~\cite{PRD}.

On a three-torus all four sums $\sum_{\mathbf{k}\neq0}r_k^2$ converge except the last, which is also the sum for the least-squeezing reference of the field chart. Least squeezing gains one order in $1/k$ in each conformal chart. It also turns the squeezing-formalism chart, whose fixed-frequency reference is not unitarily equivalent to adiabatic states~\cite{RV,GV,CMT}, into one whose least-squeezing reference is. We checked~\eqref{eq:frw} against the exact Bunch--Davies state of power-law inflation, $\chi_k=\frac{\sqrt\pi}2e^{i(\nu+1/2)\pi/2}\sqrt{-\eta}\,H^{(1)}_\nu(-k\eta)$, for $\nu=3/2$ and $\nu=1.7$. At $k|\eta|=120$ all four ratios to~\eqref{eq:frw} equal $1$ to within $2\times10^{-4}$. We also checked it against the adiabatic covariance~\eqref{eq:adcov} for a generic $a(\eta)$, and checked the entry for $g_H$ directly in the variables $(\varphi,\pi)$.

\subsection{de Sitter space at all times}

For de Sitter, $a''/a=2/\eta^2$ and $\Hc=-1/\eta$. Write $y=1/(k\eta)^2$ and set $\hbar=1$. The Bunch--Davies covariance in $(\chi,p_\chi)$ has $V_{\chi\chi}=(1+y)/2k$ and $V_{pp}=\frac k2(1-y+y^2)$~\cite{RV}. The generator is elliptic for $y<\frac12$ in the chart $(\chi,p_\chi)$ and for $y<1$ in the chart $(\chi,\tilde p_\chi)$, and hyperbolic after that.

\begin{proposition}\label{prop:ds}
The relative squeezing of the Bunch--Davies state with respect to the least-squeezing references is given as follows.
\begin{enumerate}[(a)]
\item Before the turning points (ground-state references):
\begin{equation}\label{eq:before}
\cosh2r=\frac{2-2y-y^2}{2\sqrt{1-2y}}\quad(\chi,p_\chi),\qquad \cosh2r=\frac{2-y}{2\sqrt{1-y}}\quad(\chi,\tilde p_\chi).
\end{equation}
\item After the turning points, the distance $r_\perp$ to the least-squeezing set satisfies
\begin{equation}\label{eq:after}
\sinh2r_\perp=\frac{|2-2y-y^2|}{2\sqrt{2y-1}}\quad(\chi,p_\chi),\qquad \sinh2r_\perp=\frac{|2-y|}{2\sqrt{y-1}}\quad(\chi,\tilde p_\chi).
\end{equation}
\end{enumerate}
\end{proposition}

\begin{figure}[t]
\centering
\includegraphics[width=0.8\textwidth]{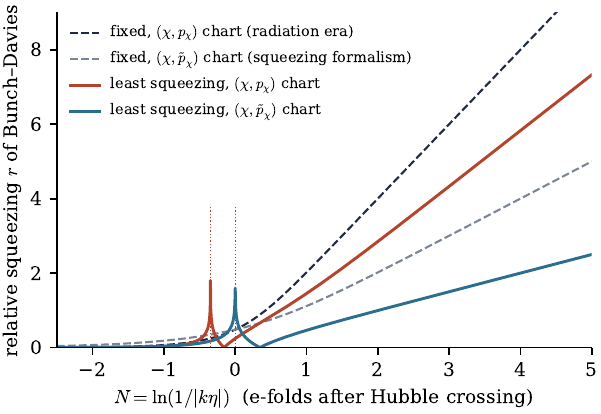}
\caption{Relative squeezing of the Bunch--Davies state in de Sitter space with respect to the fixed-frequency references (dashed) and the least-squeezing references (solid) of the two charts. After the turning points (dotted lines, $|k\eta|=\sqrt2$ and $|k\eta|=1$), the solid curves give the distance to the least-squeezing set. The narrow peaks are the logarithmic divergences at the turning points. The dashed curve for $(\chi,\tilde p_\chi)$ is also the squeezing relative to $g_H$, the least-squeezing reference of the field chart.}
\label{fig:ds}
\end{figure}

The proof is in Appendix~\ref{app:ds}. Equation~\eqref{eq:after} is the continuation of~\eqref{eq:before} through the turning point, with $\cosh$ replaced by $\sinh$ and the square root of the discriminant by that of its absolute value. Figure~\ref{fig:ds} and Table~\ref{tab:ds} compare the four references. Three features stand out.
\begin{enumerate}[(a)]
\item At a turning point the least-squeezing reference does not exist, and $r$ diverges logarithmically on both sides: $r\simeq\frac12\ln\frac34-\frac14\ln|1-2y|$ in the chart $(\chi,p_\chi)$ and $r\simeq-\frac14\ln|1-y|$ in the chart $(\chi,\tilde p_\chi)$. This is the marginal case of Corollary~\ref{cor:cases}(d).
\item At late times, with $N=\ln(1/|k\eta|)$, the Bunch--Davies state moves away from the least-squeezing references at rates $3/2$ and $1/2$ per $e$-fold; more precisely $r_\perp=\frac32N-\frac14\ln2+O(e^{-2N})$ and $r_\perp=\frac12N+O(e^{-2N})$. For the fixed-frequency references the rates are $2$ and $1$. In both charts least squeezing absorbs exactly $1/2$ per $e$-fold. The difference between the charts persists outside the Hubble radius, where the Maurer--Cartan term is not small.
\item The Bunch--Davies state lies exactly on the least-squeezing set at $|k\eta|=1/\sqrt2$ in the chart $(\chi,\tilde p_\chi)$, and at $|k\eta|=(\sqrt3-1)^{-1/2}\simeq1.169$ in the chart $(\chi,p_\chi)$.
\end{enumerate}

\begin{table}[t]
\centering\small
\begin{tabular}{@{}rrcccc@{}}
\toprule
& & \multicolumn{2}{c}{Least squeezing} & \multicolumn{2}{c}{Fixed frequency} \\
\cmidrule(lr){3-4}\cmidrule(lr){5-6}
$k\eta$ & $N$ & $(\chi,p_\chi)$ & $(\chi,\tilde p_\chi)$ & $(\chi,p_\chi)$ & $(\chi,\tilde p_\chi)$ \\
\midrule
$-0.9$ & $0.105$ & $0.3750$ & $0.3625$ & $0.5836$ & $0.5303$ \\
$-0.5$ & $0.693$ & $1.0661$ & $0.2747$ & $1.4436$ & $0.8814$ \\
$-0.1$ & $2.303$ & $3.2916$ & $1.1488$ & $4.6053$ & $2.3124$ \\
$-0.01$ & $4.605$ & $6.7346$ & $2.3026$ & $9.2103$ & $4.6053$ \\
\midrule
\multicolumn{2}{@{}l}{Rate per $e$-fold, $N\to\infty$} & $3/2$ & $1/2$ & $2$ & $1$ \\
\bottomrule
\end{tabular}
\caption{Relative squeezing of the Bunch--Davies state after the turning points. For least squeezing, the entries are $r_\perp$ of Eq.~\eqref{eq:after}. The last column is also the squeezing relative to $g_H$, the least-squeezing reference of the field chart.}
\label{tab:ds}
\end{table}

\subsection{Least-squeezing references and the field-chart benchmark}\label{sec:benchmark}

The least-squeezing reference of the field chart is $g_H$, the fixed-frequency reference of the chart $(\chi,\tilde p_\chi)$. Relative to it the Bunch--Davies state has $\sinh r=1/(2|k\eta|)$~\cite{RV,PRD}, the last column of Table~\ref{tab:ds}, and recedes at one unit per $e$-fold. The companion paper~\cite{PRD} shows that this growth is robust: every reference within a bounded distance of $g_H$ gives $r=N+O(1)$, and a reference that changes the rate must depart from $g_H$ by a correspondingly growing distance. The least-squeezing references of the conformal charts are references of this kind, and the following proposition locates them.

\begin{proposition}\label{prop:gH}
After the turning points, the distance $r$ from $g_H$ to the least-squeezing set satisfies
\begin{equation}\label{eq:gHaxis}
\sinh2r=\frac{|2-y|}{2\sqrt{2y-1}}\quad(\chi,p_\chi),\qquad \sinh2r=\frac1{\sqrt{y-1}}\quad(\chi,\tilde p_\chi).
\end{equation}
\end{proposition}

The proof is in Appendix~\ref{app:ds}. In the chart $(\chi,\tilde p_\chi)$ the least-squeezing set approaches $g_H$. In the chart $(\chi,p_\chi)$ it recedes from it as $r=\frac12N-\frac14\ln2+O(e^{-2N})$. Combined with Proposition~\ref{prop:ds} and the triangle inequality, this gives the following picture at late times.
\begin{enumerate}[(a)]
\item In the chart $(\chi,p_\chi)$, every least-squeezing reference lies at least $\frac32N+O(1)$ from the Bunch--Davies state, and hence at least $\frac12N+O(1)$ from $g_H$. Equation~\eqref{eq:gHaxis} shows that this bound is attained.
\item In the chart $(\chi,\tilde p_\chi)$, the least-squeezing references near $g_H$ see the state squeezed at the full rate of one unit per $e$-fold. The one nearest the state sees only $\frac12N+O(1)$, and lies at least $\frac12N+O(1)$ from $g_H$.
\item A non-vacuum initial state, obtained from the Bunch--Davies state by a Bogoliubov transformation with constant coefficients~\cite{LPS}, stays at the fixed distance $\sigma=\operatorname{arsinh}|\beta|$ from it. Its distance to each least-squeezing set therefore differs from that of the Bunch--Davies state by at most $\sigma$, and the late-time rates are unchanged.
\end{enumerate}
In the language of~\cite{PRD}, the least-squeezing references that change the late-time rate leave every bounded neighbourhood of the benchmark at least at half a unit per $e$-fold, while members of the $(\chi,\tilde p_\chi)$ family near $g_H$ stay inside such a neighbourhood. Least squeezing therefore does not remove the rate ambiguity of the conformal charts, but it locates it: in the chart $(\chi,\tilde p_\chi)$ the rate is $\frac12$ for the member nearest the state and $1$ for the members near $g_H$, and in the chart $(\chi,p_\chi)$ it is at least $\frac32$.

\section{Periodic systems}\label{sec:floquet}

For a $T$-periodic generator, the natural object is the monodromy $M=S(T,0)\in\Sp(\Gamma,\Om)$, and the natural functional is the displacement $\delta_M(J)=d(J,M\cdot J)$. This is chart independent whenever the chart is periodic. The displacement function of an isometry of a nonpositively curved symmetric space is convex~\cite{Eberlein}. For semisimple $M$ its minimum is the translation length $(\frac12\sum_i\ln^2|\rho_i|)^{1/2}$, with $\rho_i$ the Floquet multipliers, one per pair. For one mode everything is explicit.

\begin{proposition}\label{prop:floquet}
Let $n=1$ and $M\in SL(2,\R)$.
\begin{enumerate}[(a)]
\item If $|\Tr M|<2$, $\delta_M$ vanishes at exactly one vacuum, which is exactly periodic, a Floquet vacuum.
\item If $|\Tr M|>2$, the minimum of $\delta_M$, expressed as relative squeezing, is $r=\ln|\rho|=\mu T$, where $\mu$ is the Floquet exponent. It is attained along the axis of $M$.
\item If $|\Tr M|=2$ and $M\neq\pm \mathbf{1}$, $\inf\delta_M=0$ and the infimum is not attained.
\end{enumerate}
\end{proposition}

\begin{proof}
This is the classification of isometries of the hyperbolic plane. $M$ is conjugate to a rotation, to $\pm\diag(e^{\mu T},e^{-\mu T})$, or to $\pm$ a shear. In the hyperbolic case, $\delta_M\ge\mu T$ (in units of $r$) with equality exactly on the geodesic joining the fixed points of $M$ at infinity.
\end{proof}

For the Mathieu equation $\ddot x+(a-2q\cos2t)x=0$, with $T=\pi$, direct minimization over $\mathcal S_1$ gives the following values.
\begin{center}\small
\begin{tabular}{@{}ccccl@{}}
\toprule
$(a,q)$ & $|\Tr M|$ & $\mu$ & Minimal $r$ per period & \\
\midrule
$(2.0,0.3)$ & $0.6285$ & $0$ & $0$ & stable band; periodic vacuum \\
$(1.0,0.3)$ & $2.2215$ & $0.14846$ & $0.4664=\mu\pi$ & first instability tongue \\
$(4.0,1.5)$ & $2.1072$ & $0.10378$ & $0.3260=\mu\pi$ & second instability tongue \\
\bottomrule
\end{tabular}
\end{center}
Two-mode monodromies, a loxodromic one (four complex multipliers $\rho,\bar\rho,\rho^{-1},\bar\rho^{-1}$ with $|\rho|>1$) and a product of a stable and an unstable one, give the translation-length formula to $10^{-6}$. In an instability band the monodromy moves every vacuum by at least $\mu T$ per period. The exponential growth of occupation numbers responsible for preheating~\cite{KLS} is therefore the minimal squeezing of the band: no reference chosen periodically removes it.

\section{Discussion}\label{sec:discussion}

Least squeezing gives a reference for every quadratic dynamics whose generator is semisimple. Where an instantaneous ground state exists, it reproduces it. Where it does not, it gives a family of references, together with the minimal squeezing that any reference must attribute to the dynamics. Its input is the generator at one instant, in a given chart, and the geometry of the space of vacua: no renormalization and no smearing function enters, and the chart enters only through its Maurer--Cartan form.

It is also limited in definite ways, and the limitations are part of its content. For unstable modes it does not select a single reference, and it identifies the ambiguity exactly: for one mode it is the choice of a time origin along the flow. It is not adiabatically stable for unstable modes (Proposition~\ref{prop:adiabatic}). At transitions between stability and instability no least-squeezing reference exists, and the distance from any fixed state to the least-squeezing references diverges logarithmically. Outside the Hubble radius it remains chart dependent: in de Sitter space the late-time rate of the Bunch--Davies state relative to it is $\frac32$, $\frac12$ or $1$ per $e$-fold, depending on the chart and on the member of the family. In the ultraviolet it is robust under momentum redefinitions: it removes the momentum ambiguity of the instantaneous ground state, it is one order closer to adiabatic states than fixed-frequency references, and in the conformal charts it is unitarily equivalent to them in three dimensions. It is not robust under rescalings of the field: in the field chart it returns the instantaneous ground state of the field Hamiltonian, which lies at $|\Hc|/2k$ from adiabatic states.

Comparison with other prescriptions clarifies these roles. The instantaneous vacuum of~\cite{ANA,FP22,FP} and the states of low energy of~\cite{Olbermann} are defined through the stress-energy tensor. They select a unique state, which the latter guarantee to be Hadamard, at the price of a renormalization scheme or a smearing function. Hamiltonian diagonalization~\cite{ENMM} chooses time-dependent variables in which the Hamiltonian has no pair-creating terms. In our language it is a reference transported by the dynamics, whose squeezing part vanishes identically once the Maurer--Cartan term is included, and its freedom is fixed by ultraviolet conditions. Least squeezing is the instantaneous counterpart of this construction. A natural question is whether a least-squeezing reference chosen at one time, transported by the dynamics, stays close to the least-squeezing references at later times. For stable modes it does, adiabatically; for unstable modes Proposition~\ref{prop:adiabatic} shows that it does not.

The companion paper~\cite{PRD} takes the reference $g_H$ as given and asks how much the reported squeezing can change. Its comparison bound shows that bounded changes of the state and of the reference change each relative squeezing parameter by at most the sum of their sizes. In power-law inflation every reference within a bounded distance of $g_H$ therefore gives the same leading growth $p\ln(1/|k\eta|)$, with an offset fixed by the late-time spectrum. Section~\ref{sec:benchmark} shows that $g_H$ is itself a least-squeezing reference, and that the least-squeezing references of the conformal charts leave this class at a definite rate. The two analyses answer different questions: least squeezing proposes references, and the robustness bounds measure what choosing among them changes. Neither selects a preferred observer.

Three directions seem worth pursuing. The first concerns fields. The space of field vacua is an infinite-dimensional Siegel space, and its unitary equivalence classes are the sets of vacua at finite distance from one another~\cite{RV,Shale}. Corollary~\ref{cor:fock} and the comparison across times in Section~\ref{sec:charts} suggest a geometric formulation of the uniqueness results of~\cite{CMV,CGCMV,CMV21} in that language. The second is a chart-independent prescription for modes that cross a turning point. One candidate is the monodromy between two stable epochs, to which Section~\ref{sec:floquet} applies once the charts at both ends are fixed. The third is entanglement. For an unstable quadratic Hamiltonian the entanglement entropy of a subsystem grows at a rate set by the same Lyapunov exponents that fix the minimal squeezing power~\cite{BHY18,HBMR}. Entanglement between the modes $\pm\vec k$ is quantified relative to a choice of mode decomposition and reference vacuum, and least-squeezing references would give a reference-minimal measure of it. Local subsystems, built from field modes of compact support, need no reference vacuum; for them the entanglement of the Bunch--Davies state has been characterized in Refs.~\cite{RAB,RABlong}, and the partner construction of~\cite{AMNRY} locates it.

\section*{Acknowledgments}
The geometric viewpoint of this paper and of Refs.~\cite{RV,PRD} grew out of harmonic-oscillator notes by J.~C.\ and A.~C.\ and a talk at the BIRS--CMO workshop~\cite{cmo}. A.~C.\ thanks Steph and Fide for discussions and support. This work received no external funding. Anthropic Claude was used for drafting, LaTeX preparation and the verification scripts. The authors checked the derivations, the code and the text, and take full responsibility for them.

\section*{Data availability}
All data that support the findings of this study are included within the article. Scripts that verify every closed form and every number in the text, in 83 checks, and that generate Figures~\ref{fig:disk} and~\ref{fig:ds}, are provided as ancillary files.

\appendix

\section{One-mode formulas}\label{app:onemode}

Set $\hbar=1$. A one-mode vacuum is a metric $g=\bigl(\begin{smallmatrix}A&B\\B&C\end{smallmatrix}\bigr)$ with $AC-B^2=1$, $A>0$, with covariance $V=\frac12g^{-1}$, so that $A=2V_{pp}$, $B=-2V_{qp}$ and $C=2V_{qq}$. These matrices form the upper sheet of the hyperboloid $AC-B^2=1$ in $\mathbb{R}^{1,2}$ Minkowski space with quadratic form $AC-B^2$. For two vacua,
\begin{equation}\label{eq:mink}
\cosh2r=\tfrac12\Tr(g_1^{-1}g_2)=\tfrac12(A_1C_2+C_1A_2)-B_1B_2 ,
\end{equation}
the Minkowski product $\langle X_1,X_2\rangle$ of $X_i=(A_i,B_i,C_i)$. Thus $2r$ is the hyperbolic distance of curvature $-1$.

\emph{Ground states.} If $F=\Pi M$, with $M$ the Hessian of the Hamiltonian and $\det M>0$, the vacuum $g_*=\pm M/\sqrt{\det M}$, with the sign that makes it positive, commutes with $F$ in the sense $g_*F=-F^{\rm T}g_*$, so $F\in\mathfrak k_{J_*}$ and $\Phi(F,J_*)=0$.

\emph{Diagonal references.} For $g_0=\diag(w,1/w)$, Eq.~\eqref{eq:mink} gives $\cosh2r=wV_{qq}+V_{pp}/w$. With $\alpha=wV_{qq}$ and $V_{pp}=(\frac14+V_{qp}^2)/V_{qq}$, this is Eq.~\eqref{eq:sinh}, which avoids cancellations when $r$ is small.

\emph{The least-squeezing axis.} For $F=\bigl(\begin{smallmatrix}0&1\\\lambda^2&0\end{smallmatrix}\bigr)$, $F$ is $g$-self-adjoint, and hence $g\in\Min(F)$, if and only if $A=\lambda^2C$. This is the plane section $\langle X,N\rangle=0$ of the hyperboloid, with unit spacelike normal $N=(-\lambda,0,1/\lambda)$ in coordinates $(A,B,C)$. The hyperbolic distance from a point $X$ to this geodesic satisfies $\sinh2r_\perp=|\langle X,N\rangle|=|A-\lambda^2C|/2\lambda$, that is,
\begin{equation}\label{eq:axisdist}
\sinh2r_\perp=\frac{|V_{pp}-\lambda^2V_{qq}|}{\lambda}.
\end{equation}
The axis is the orbit of $\diag(\lambda,1/\lambda)$ under the flow of $F$, as Corollary~\ref{cor:cases}(c) requires.

\section{de Sitter computations}\label{app:ds}

With $\hbar=1$ and $k=1$, the Bunch--Davies covariance in $(\chi,p_\chi)$ has $V_{\chi\chi}=(1+y)/2$ and $V_{pp}=\frac12(1-y+y^2)$, with $y=1/\eta^2$~\cite{RV}.

\emph{Chart $(\chi,p_\chi)$.} The generator is $F=\bigl(\begin{smallmatrix}0&1\\2y-1&0\end{smallmatrix}\bigr)$. For $y<\frac12$ the least-squeezing reference is $\diag(\omega,1/\omega)$ with $\omega^2=1-2y$, and $\cosh2r=\omega V_{\chi\chi}+V_{pp}/\omega$, which simplifies to the first formula in~\eqref{eq:before}. For $y>\frac12$, Eq.~\eqref{eq:axisdist} with $\lambda^2=2y-1$ gives the first formula in~\eqref{eq:after}, since $V_{pp}-(2y-1)V_{\chi\chi}=\frac12(2-2y-y^2)$.

\emph{Chart $(\chi,\tilde p_\chi)$.} By Proposition~\ref{prop:MC}, its least-squeezing set, pulled back to $(\chi,p_\chi)$, is that of $F+T^{-1}\dot T=\bigl(\begin{smallmatrix}0&1\\y-1&0\end{smallmatrix}\bigr)$, since $\Hc'=y$. The same steps with $\omega^2=1-y$ and $\lambda^2=y-1$, and $V_{pp}-(y-1)V_{\chi\chi}=\frac12(2-y)$, give the second formulas.

\emph{Asymptotics.} For $y\to0$, \eqref{eq:before} gives $r\simeq y^{3/2}/2$ and $r\simeq y/4$, in agreement with Proposition~\ref{prop:frw}. For $y\to\infty$, \eqref{eq:after} gives $r_\perp=\frac34\ln y-\frac14\ln2+O(y^{-1})=\frac32N-\frac14\ln2+O(e^{-2N})$ and $r_\perp=\frac14\ln y+O(y^{-1})=\frac12N+O(e^{-2N})$. The fixed-frequency references have $\sinh r=y/2$ and $\sinh r=\sqrt y/2$~\cite{RV}, hence rates $2$ and $1$. The zeros of $2-y$ and of $2-2y-y^2$ on the hyperbolic side give the instants of feature~(c) in Section~\ref{sec:cosmo}.

\emph{Distances from $g_H$.} In $(\chi,p_\chi)$, $g_H$ is the pullback of $\diag(1,1)$ under $\tilde p_\chi=p_\chi-\Hc\chi$. Since $\Hc^2=y$,
\begin{equation}
g_H=\begin{pmatrix}1+y&-\sqrt y\\-\sqrt y&1\end{pmatrix},
\end{equation}
so that $A=1+y$ and $C=1$ in the notation of Appendix~\ref{app:onemode}. The distance to the axis is $\sinh2r_\perp=|A-\lambda^2C|/2\lambda$, and $\lambda^2=2y-1$ and $\lambda^2=y-1$ give Eq.~\eqref{eq:gHaxis}. In the same notation the Bunch--Davies state has $A=1-y+y^2$, $B=-y^{3/2}$ and $C=1+y$, and Eq.~\eqref{eq:mink} gives $\cosh2r=1+y/2$ relative to $g_H$, that is, $\sinh r=\sqrt y/2=1/(2|k\eta|)$.


\begin{thebibliography}{99}
\bibitem{RV} Corichi A and Cortez J 2026 Geometry of squeezed states: the phase-space metric, relative vacua and cosmology (arXiv:2611.21426)
\bibitem{BHY} Bianchi E, Hackl L and Yokomizo N 2015 Entanglement entropy of squeezed vacua on a lattice \textit{Phys.\ Rev.\ D} \textbf{92} 085045
\bibitem{HacklBianchi} Hackl L and Bianchi E 2021 Bosonic and fermionic Gaussian states from K\"ahler structures \textit{SciPost Phys.\ Core} \textbf{4} 025
\bibitem{ABRM} Agullo I, Bonga B and Ribes Metidieri P 2022 Does inflation squeeze cosmological perturbations? \textit{J.\ Cosmol.\ Astropart.\ Phys.} JCAP09(2022)032
\bibitem{GS} Grishchuk L P and Sidorov Y V 1990 Squeezed quantum states of relic gravitons and primordial density fluctuations \textit{Phys.\ Rev.\ D} \textbf{42} 3413
\bibitem{AFJP} Albrecht A, Ferreira P, Joyce M and Prokopec T 1994 Inflation and squeezed quantum states \textit{Phys.\ Rev.\ D} \textbf{50} 4807
\bibitem{GV} Grain J and Vennin V 2020 Canonical transformations and squeezing formalism in cosmology \textit{J.\ Cosmol.\ Astropart.\ Phys.} JCAP02(2020)022
\bibitem{Fulling} Fulling S A 1979 Remarks on positive frequency and Hamiltonians in expanding universes \textit{Gen.\ Relativ.\ Gravit.} \textbf{10} 807
\bibitem{BirrellDavies} Birrell N D and Davies P C W 1982 \textit{Quantum Fields in Curved Space} (Cambridge: Cambridge University Press)
\bibitem{ANA} Agullo I, Nelson W and Ashtekar A 2015 Preferred instantaneous vacuum for linear scalar fields in cosmological space-times \textit{Phys.\ Rev.\ D} \textbf{91} 064051
\bibitem{FP22} Ferreiro A and Pla S 2022 Adiabatic regularization and preferred vacuum state for the $\lambda\phi^4$ field theory in cosmological spacetimes \textit{Phys.\ Rev.\ D} \textbf{106} 065015
\bibitem{FP} Ferreiro A and Pla S 2023 Instantaneous vacuum and states of low energy for a scalar field in cosmological backgrounds \textit{J. Phys.: Conf. Ser.} \textbf{2531} 012008
\bibitem{Olbermann} Olbermann H 2007 States of low energy on Robertson--Walker spacetimes \textit{Class.\ Quantum Grav.} \textbf{24} 5011
\bibitem{ENMM} Elizaga Navascu\'es B, Mena Marug\'an G A and Thiemann T 2019 Hamiltonian diagonalization in hybrid quantum cosmology \textit{Class.\ Quantum Grav.} \textbf{36} 185010
\bibitem{PRD} Corichi A and Cortez J 2026 Reference dependence and robustness of cosmological squeezing, companion paper, in preparation
\bibitem{KN} Kempf G and Ness L 1979 The length of vectors in representation spaces \textit{Algebraic Geometry (Lecture Notes in Mathematics vol 732)} ed K L{\o}nsted (Berlin: Springer) pp 233--43
\bibitem{RS} Richardson R W and Slodowy P J 1990 Minimum vectors for real reductive algebraic groups \textit{J.\ Lond.\ Math.\ Soc.} \textbf{42} 409--29
\bibitem{BHY18} Bianchi E, Hackl L and Yokomizo N 2018 Linear growth of the entanglement entropy and the Kolmogorov--Sinai rate \textit{J.\ High Energy Phys.} JHEP03(2018)025
\bibitem{HBMR} Hackl L, Bianchi E, Modak R and Rigol M 2018 Entanglement production in bosonic systems: linear and logarithmic growth \textit{Phys.\ Rev.\ A} \textbf{97} 032321
\bibitem{CMV} Cortez J, Mena Marug\'an G A, Olmedo J and Velhinho J M 2010 A unique Fock quantization for fields in non-stationary spacetimes \textit{J.\ Cosmol.\ Astropart.\ Phys.} JCAP10(2010)030
\bibitem{CGCMV} Castell\'o Gomar L, Cortez J, Mart\'in-de Blas D, Mena Marug\'an G A and Velhinho J M 2012 Uniqueness of the Fock quantization of scalar fields in spatially flat cosmological spacetimes \textit{J.\ Cosmol.\ Astropart.\ Phys.} JCAP11(2012)001
\bibitem{CMV21} Cortez J, Mena Marug\'an G A and Velhinho J M 2021 A brief overview of results about uniqueness of the quantization in cosmology \textit{Universe} \textbf{7} 299
\bibitem{CMT} Corichi A and Cortez J 2026 Canonical momentum transformations and inequivalent quantum field representations, in preparation
\bibitem{CFT} Chi I, Fraas M and Tan T 2025 Poincar\'e disk as a model of squeezed states of a harmonic oscillator \textit{J.\ Math.\ Phys.} \textbf{66} 062101 (arXiv:2404.07905)
\bibitem{Eberlein} Eberlein P 1996 \textit{Geometry of Nonpositively Curved Manifolds} (Chicago: University of Chicago Press)
\bibitem{Siegel} Siegel C L 1943 Symplectic geometry \textit{Amer.\ J.\ Math.} \textbf{65} 1
\bibitem{HornJohnson} Horn R A and Johnson C R 2013 \textit{Matrix Analysis} 2nd edn (Cambridge: Cambridge University Press)
\bibitem{Knapp} Knapp A W 2002 \textit{Lie Groups Beyond an Introduction} 2nd edn (Boston: Birkh\"auser)
\bibitem{CollingwoodMcGovern} Collingwood D H and McGovern W M 1993 \textit{Nilpotent Orbits in Semisimple Lie Algebras} (New York: Van Nostrand Reinhold)
\bibitem{Arnold} Arnold V I 1989 \textit{Mathematical Methods of Classical Mechanics} 2nd edn (New York: Springer) 
\bibitem{YS} Yakubovich V A and Starzhinskii V M 1975 \textit{Linear Differential Equations with Periodic Coefficients} (New York: Wiley)
\bibitem{Parker} Parker L 1969 Quantized fields and particle creation in expanding universes. I \textit{Phys.\ Rev.} \textbf{183} 1057
\bibitem{Shale} Shale D 1962 Linear symmetries of free boson fields \textit{Trans.\ Amer.\ Math.\ Soc.} \textbf{103} 149
\bibitem{MFB} Mukhanov V F, Feldman H A and Brandenberger R H 1992 Theory of cosmological perturbations \textit{Phys.\ Rep.} \textbf{215} 203
\bibitem{LPS} Lesgourgues J, Polarski D and Starobinsky A A 1997 Quantum-to-classical transition of cosmological perturbations for non-vacuum initial states \textit{Nucl.\ Phys.\ B} \textbf{497} 479
\bibitem{KLS} Kofman L, Linde A and Starobinsky A A 1997 Towards the theory of reheating after inflation \textit{Phys.\ Rev.\ D} \textbf{56} 3258
\bibitem{RAB} Ribes-Metidieri P, Agullo I and Bonga B 2024 Inflation does not create entanglement in local observables (arXiv:2409.16366)
\bibitem{RABlong} Ribes-Metidieri P, Agullo I and Bonga B 2026 Entanglement and correlations between local observables in de Sitter spacetime \textit{Phys.\ Rev.\ D} \textbf{113} 065001
\bibitem{AMNRY} Agullo I, Mart\'in-Mart\'inez E, Nadal-Gisbert S, Ribes-Metidieri P and Yamaguchi K 2025 Correlation and entanglement partners in Gaussian systems (arXiv:2512.11055)
\bibitem{cmo} Corichi A 2022 Geometry in quantum theory and `squeezed states', talk at the BIRS--CMO workshop 22w5177 \textit{Mathematical and Conceptual Aspects of Quantum Theory} (Oaxaca, M\'exico)
\end{thebibliography}
\end{document}